\documentclass[reprint,aps,pre,superscriptaddress]{revtex4-2}
\usepackage{graphicx,amsmath,amssymb,booktabs,xcolor,tikz}
\usepackage[colorlinks=true,linkcolor=blue!50!black,citecolor=blue!50!black]{hyperref}
\newcommand{\sgn}{\operatorname{sgn}}
\newcommand{\Neigh}{\mathcal N}
\newcommand{\bsig}{\boldsymbol{\sigma}}
\newcommand{\localstructure}[3]{%
  \begin{tikzpicture}[x=1.6mm,y=-1.6mm,baseline=(current bounding box.center)]
    \foreach \gridrow/\gridcol in {#3}{\fill[black] (\gridcol,\gridrow) rectangle ++(1,1);}
    \foreach \x in {0,...,#1}{\draw[gray,line width=0.25pt] (\x,0)--(\x,#2);}
    \foreach \y in {0,...,#2}{\draw[gray,line width=0.25pt] (0,\y)--(#1,\y);}
  \end{tikzpicture}}
\numberwithin{equation}{section}

\begin{document}
\title{Mechanisms of Nonequilibrium Dynamical Phase Transitions in a Continuous-State Game of Life}
\author{Zi-Heng Zhu}
\email{zhuziheng24@gscaep.ac.cn}
\affiliation{Graduate School of China Academy of Engineering Physics, Beijing 100193, China}

\begin{abstract}
We propose a new approach that makes the Game of Life continuous by replacing the sign function in its Ising-type local-field update with a hyperbolic tangent. This approach introduces a temperature-like control parameter, which allows the nonequilibrium phase transitions of the model to be studied. At fixed parameter values, the system exhibits uniform stationary, uniform oscillatory, active, and sparse localized regimes. At the high-temperature end, we analyze the first two period-doubling instabilities of the uniform trajectory; at the low-temperature end, we identify a weak-field feedback mechanism that destabilizes localized structures upon heating. The thresholds of these localized instabilities lie within the parameter range over which macroscopic activity changes. Under periodic thermal pulses, sparse random initial configurations can evolve toward extinction, ordered growth, or irregular activity. The competition between ordered-growth seeds and interfering clusters yields a Poisson approximation for the ordering probability, predicting a nonmonotonic dependence on the initial live-cell probability.

\end{abstract}
\maketitle

\section{Introduction}\label{sec:intro}
How collective behavior emerges from microscopic interactions is a central question in physics~\cite{Anderson1972}. Cellular automata offer a simple setting in which to study this question. Each site evolves according to a rule that depends only on the states in a finite neighborhood, yet repeated application of the rule can generate complex patterns in space and time~\cite{Wolfram1983,Wolfram1984}. In Conway's Game of Life (Life)~\cite{Gardner1970}, the same rule sustains still lifes, oscillators, and traveling patterns. What allows these structures to persist, and under what conditions can activity spread beyond them?

The spread and decay of activity are central to the study of nonequilibrium phase transitions, particularly transitions into absorbing states~\cite{Hinrichsen2000,Odor2004}. Studies of Life and related automata have explored stochastic extensions~\cite{SchulmanSeiden1978,BennettGrinstein1985}, self-organized criticality~\cite{BakChenCreutz1989}, and the effects of asynchronous updating~\cite{BlokBergersen1999}. To connect phase transitions and near-critical behavior in these systems~\cite{NordfalkAlstrom1996,ReiaKinouchi2014,VieiraGolesHerrmann2021} to individual structures, one would like to know when a still life or an oscillator loses stability as the rule varies. In binary Life, even a single cell flip is a finite perturbation, so one cannot directly linearize the dynamics about these orbits.

With a continuous state variable, a cell can be perturbed by an arbitrarily small amount. SmoothLife and Lenia also extend the dynamics to continuous space and time~\cite{Rafler2011,Chan2019}. In a continuous space-time variant of Life, the proliferation of localized structures accompanies a transition from dilute to dense patterns~\cite{GuilletJulicher2026}. The logistic Game of Life retains discrete space and time and exhibits transitions in activity and connectivity as a deterministic update parameter varies~\cite{Ibrahimi2019,Akgun2026}. Our aim is to follow the periodic orbits associated with familiar Life structures as the dynamics departs smoothly from the binary limit, while retaining the original lattice and synchronous updates.

The evolution of probabilistic cellular automata can be mapped onto the equilibrium statistics of Ising models in one higher dimension~\cite{DomanyKinzel1984}, while deterministic automata can simulate Ising dynamics~\cite{Creutz1986}. Cellular automaton trajectories have also been used to determine the ground states of classical spin models in one higher dimension~\cite{Sfairopoulos2023,Sfairopoulos2026a,Sfairopoulos2026b}. In previous work~\cite{ZhuChenMapping}, we proposed a different mapping that reproduces the binary rule at each time step on the original lattice. State-dependent couplings generate Ising local fields, and all cells update synchronously according to the signs of these fields. For Life, the field is a quadratic function of the cell state and the sum of its neighbors' states. This raises the question of how localized structures respond when the field magnitude also enters the update.

In Sec.~\ref{sec:model}, we replace the sign function by a hyperbolic tangent. The parameter $\beta$ controls the field response and plays a role analogous to inverse temperature in this deterministic map. Section~\ref{sec:constant} examines two instabilities at constant $\beta$. The uniform trajectory undergoes period doubling at small $\beta$. At the other end of the parameter range, feedback at weak-field sites destabilizes localized structures upon heating. We then ask whether periodic modulation of the same response can turn a localized oscillator into a source of ordered growth. In Sec.~\ref{sec:driven}, we use isolated cluster trajectories to estimate the probability of such growth from random initial states. In Sec.~\ref{sec:discussion}, we assess how far these local mechanisms explain collective behavior.

\section{Continuous-state Game of Life}\label{sec:model}
Identifying the two states of a binary cellular automaton with Ising spins $\sigma_i=\pm1$ maps it onto an Ising model. In Ref.~\cite{ZhuChenMapping}, we proved rigorously that every finite-neighborhood binary rule admits a local field whose sign reproduces its output for every configuration. When each site belongs to a local triangle, as in the Moore neighborhood, any prescribed field can be generated by symmetric, state-dependent couplings $J_{ij}[\bsig]=J_{ji}[\bsig]$. These couplings define the Ising-type Hamiltonian
\begin{equation}
 H[\bsig]=-\frac{1}{2}\sum_{i,j}J_{ij}[\bsig]\,\sigma_i\sigma_j-\sum_i h_i^{(0)}\sigma_i ,
 \label{eq:ising-energy}
\end{equation}
where $h_i^{(0)}$ is a constant field. The dynamics is the synchronous local-field update
\begin{equation}
 \begin{aligned}
  \sigma_i(t+1)&=\sgn h_i[\bsig(t)],\\
  h_i[\bsig]&=h_i^{(0)}+\sum_j J_{ij}[\bsig]\,\sigma_j ,
 \end{aligned}
 \label{eq:binary-update}
\end{equation}
with all fields evaluated at time $t$. For B3/S23 on the square lattice, with $S_i=\sum_{j\in\Neigh(i)}\sigma_j=\sum_j M_{ij}\sigma_j$ the sum over the eight Moore neighbors and $M_{ij}$ the Moore adjacency matrix, the couplings and local field are
\begin{equation}
 \begin{aligned}
  J_{ij}[\bsig]={}&-\frac54 M_{ij}-\frac14 M_{ij}(S_i+S_j)\\
  &+\frac14\sum_k M_{ik}M_{jk}\sigma_k,\qquad i\ne j,
 \end{aligned}
 \label{eq:life-coupling}
\end{equation}
with $J_{ii}=0$ and $h_i^{(0)}=-\frac12$, and
\begin{equation}
 h_i[\bsig]=-\frac12-\frac54 S_i-\frac14 S_i^2
                       -\frac14\sigma_i S_i .
 \label{eq:field}
\end{equation}

We extend the state variable to $\sigma_i\in[-1,1]$, retaining the field in Eq.~\eqref{eq:field} and replacing the sign function by a hyperbolic tangent,
\begin{equation}
 \sigma_i(t+1)=\tanh\!\left(\beta h_i[\bsig(t)]\right).
 \label{eq:update}
\end{equation}
The dimensionless parameter $\beta>0$ is an inverse-temperature-type control parameter. For convenience, we use temperature language: decreasing $\beta$ is called heating and increasing $\beta$ cooling, and we refer to small- and large-$\beta$ behavior as high and low temperature. This is only an analogy to thermodynamic temperature: Eq.~\eqref{eq:update} is a deterministic map, with no stochastic thermal noise or detailed balance. For small $\beta$ the local states approach zero, while at large $\beta$ the field response approaches saturation. The binary fields satisfy $|h_i|\geq1/2$, so trajectories starting from binary configurations reproduce those of Life at any fixed finite generation as $\beta\to\infty$.

\section{Nonequilibrium dynamical phase transitions}\label{sec:constant}
\subsection{Dynamical regimes}\label{sec:regimes}
\begin{figure*}[t]
 \centering
 \includegraphics[width=0.96\textwidth]{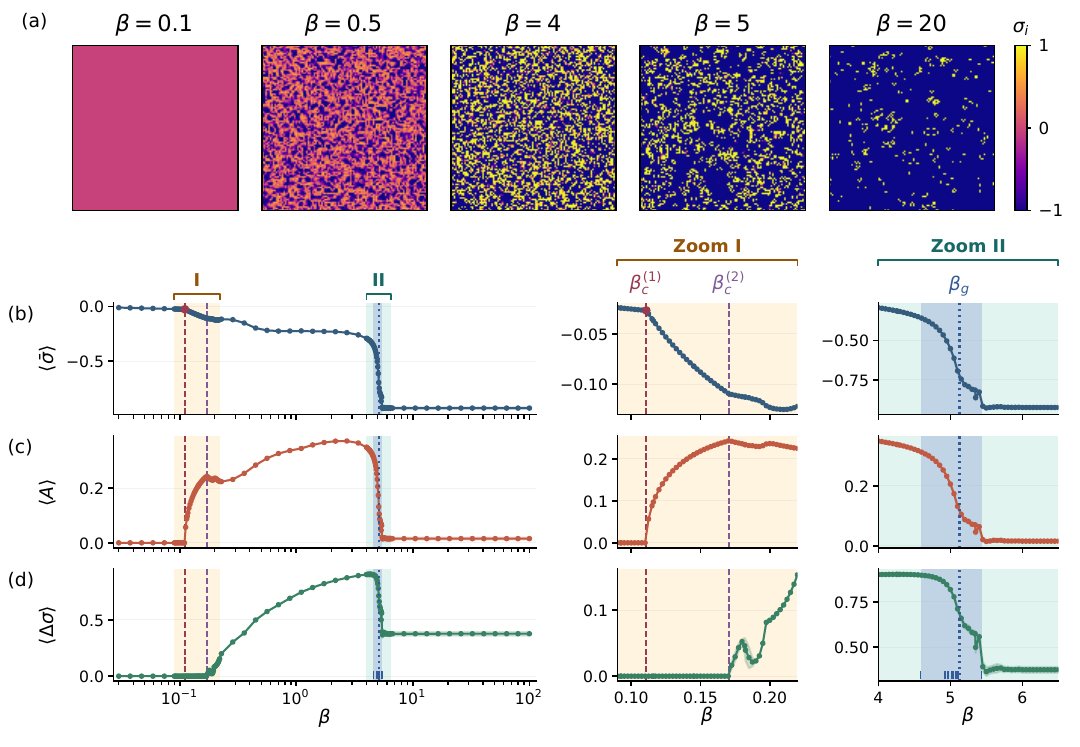}
 \caption{Dynamical regimes at constant $\beta$: uniform stationary, uniform oscillatory, active, and sparse localized.
 (a) Configurations after 1200 updates on a $160\times160$ periodic lattice, starting from the same random binary configuration with live-cell probability $p=0.35$.
 (b)--(d) Time-averaged observables on a $192\times192$ periodic lattice, with 1500 transient and 300 measurement updates. Bands around the curves show the standard deviation over 12 random starts. In each row, Zoom I and Zoom II show the marked intervals of the logarithmic plot on linear $\beta$ axes. Dashed lines mark $\beta_c^{(1)}$ and $\beta_c^{(2)}$. The blue band within interval II spans the localized instability thresholds in Table~\ref{tab:thresholds}, and the dotted line indicates $\beta_g$.}
 \label{fig:regimes}
\end{figure*}

To characterize the temporal and spatial variations of the trajectories at constant $\beta$, we consider the spatial mean, activity, and spatial standard deviation,
\begin{align}
 \bar{\sigma}(t)&=\frac1N\sum_i\sigma_i(t),\notag\\
 A(t)&=\frac1{2N}\sum_i|\sigma_i(t+1)-\sigma_i(t)|,\notag\\
 \Delta\sigma(t)&=\left[\frac1N\sum_i
          (\sigma_i(t)-\bar{\sigma}(t))^2\right]^{1/2}.
 \label{eq:observables}
\end{align}
Here $N$ is the number of sites. Figure~\ref{fig:regimes} shows representative configurations at different constant values of $\beta$ together with the time-averaged observables.

Starting from small $\beta$, activity first appears while spatial variations remain zero, indicating a transition from the uniform stationary phase to the uniform oscillatory phase. Further cooling produces spatially nonuniform, extended activity, which we refer to as the active phase. At the low-temperature end, the mean state approaches the dead limit and the activity decreases, returning to a sparse, Life-like localized regime of still lifes and oscillators on a dead background. We analyze the instabilities at the two ends below.

\subsection{High-temperature period-doubling instabilities}\label{sec:uniform}
In the high-temperature stationary phase, every site has the same time-independent state $\sigma_i(t)=m_*$, and hence $S_i=8m_*$. Substituting this configuration into Eq.~\eqref{eq:update} gives the self-consistency equation
\begin{equation}
 m_*=\tanh[\beta(-\tfrac12-10m_*-18m_*^2)] .
 \label{eq:uniform-map}
\end{equation}
To determine its stability against spatial perturbations, we write
\begin{equation}
 \sigma_i(t)=m_*+\delta m_{\vec k}(t)e^{\mathrm{i}\vec k\cdot\vec r_i}.
 \label{eq:uniform-perturbation}
\end{equation}
For a Fourier perturbation, $\delta S_i(t)=\eta(\vec k)\delta\sigma_i(t)$ with $\eta(\vec k)=2\cos k_x+2\cos k_y+4\cos k_x\cos k_y$ the Fourier eigenvalue of the Moore adjacency matrix. Linearizing Eqs.~\eqref{eq:field} and \eqref{eq:update} about the uniform fixed point gives $\delta m_{\vec k}(t+1)=\mu(\vec k)\delta m_{\vec k}(t)$, with
\begin{equation}
 \mu(\vec k)=\beta(1-m_*^2)
 \left[-2m_*-\frac{5+17m_*}{4}\eta(\vec k)\right].
 \label{eq:uniform-multiplier}
\end{equation}
The fixed point is stable if $|\mu(\vec k)|<1$ for every wave vector. Since $\mu$ is affine in $\eta$ and $-4\leq\eta\leq8$, its maximum magnitude is obtained by comparing the two endpoints. On the branch defined by Eq.~\eqref{eq:uniform-map}, the largest magnitude occurs at $\eta(0)=8$. The first loss of stability therefore satisfies
\begin{equation}
 \mu(0)=\beta(1-m_*^2)(-10-36m_*)=-1.
 \label{eq:uniform-first-flip}
\end{equation}
Solving this condition together with Eq.~\eqref{eq:uniform-map} gives $\beta_c^{(1)}\simeq0.11083$. The negative multiplier produces a perturbation alternating in time, and the zero wave vector implies that all sites oscillate in phase.

The nonlinear expansion around the fixed point gives a supercritical period-doubling bifurcation (Appendix~\ref{app:bifurcation}). Beyond $\beta_c^{(1)}$, the uniform state evolves according to $m_{t+1}=f_\beta(m_t)$ and the period-two orbit satisfies
\begin{equation}
 f_\beta(m_1)=m_2,\qquad f_\beta(m_2)=m_1 .
 \label{eq:uniform-period-two}
\end{equation}
Its activity is $\langle A\rangle=|m_1-m_2|/2$, which close to the bifurcation follows
\begin{equation}
 \langle A\rangle\propto(\beta-\beta_c^{(1)})^{1/2}.
 \label{eq:activity-scaling}
\end{equation}
To determine the stability of this orbit, we apply the same linearization to the time-dependent uniform trajectory, with $m_t$ in the field and $m_{t+1}$ in the update, obtaining
\begin{equation}
 \mu_t(\vec k)=\beta(1-m_{t+1}^2)
 \left[-2m_t-\frac{5+17m_t}{4}\eta(\vec k)\right].
 \label{eq:uniform-time-multiplier}
\end{equation}
Over one period the perturbation is multiplied by $\mathcal M(\vec k)=\mu_2(\vec k)\mu_1(\vec k)$. Stability requires $|\mathcal M(\vec k)|<1$ for all wave vectors. The product is quadratic in $\eta$, so we check both endpoints and any interior extremum. Continuing the period-two branch, its first instability again occurs at $\vec k=0$, where $\mathcal M(0)=-1$. Solving this condition with Eq.~\eqref{eq:uniform-period-two} gives $\beta_c^{(2)}\simeq0.17068$. The uniform period-two trajectory is thus linearly stable for $\beta_c^{(1)}<\beta<\beta_c^{(2)}$.

\begin{figure}[t]
 \centering
 \includegraphics[width=\columnwidth]{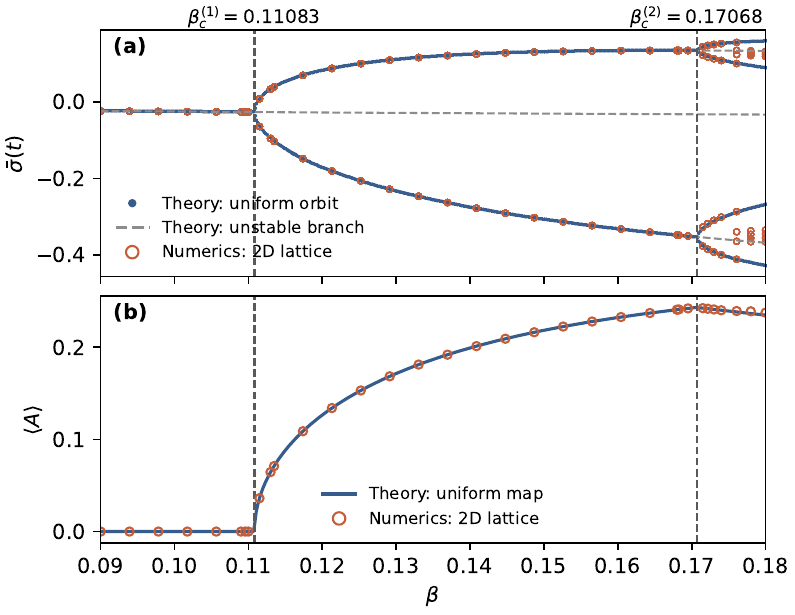}
 \caption{First two period-doubling instabilities.
 (a) Trajectories of the uniform map and instantaneous spatial means from lattice simulations. Dashed curves show the unstable branches.
 (b) Time-averaged activity. Vertical lines indicate the theoretical instability thresholds.
 Simulations use two random initial configurations with $p=0.35$ on $48\times48$ periodic lattices, with 2400 transient and 256 measurement updates.}
 \label{fig:uniform}
\end{figure}

Figure~\ref{fig:uniform} compares the uniform-map prediction with full lattice simulations. The two instabilities account for the successive changes of the uniform dynamics, and beyond $\beta_c^{(2)}$ the uniform map undergoes further period-doubling bifurcations and enters chaos. Both instabilities occur at zero wave vector, so they do not by themselves describe how spatially nonuniform activity appears.

\subsection{Low-temperature instability of localized structures}\label{sec:local}
We now turn to the low-temperature end, where heating destabilizes the sparse localized regime. We attribute this onset to cluster growth: sustained activity requires active clusters to generate enough active offspring to replace themselves. In the dilute independent-cluster approximation, the balance between growth and decay occurs at $\beta_g\simeq5.125$ (Appendix~\ref{app:regeneration}).

The onset marked by $\beta_g$ reflects the instability of localized structures. At large $\beta$, the states of localized still lifes and oscillators are close to their binary values. Perturbations of the dead background are strongly suppressed by saturation, while sites with the smallest local field magnitudes respond appreciably. The response of these weak-field sites controls the stability of the localized structure.

To make this picture quantitative, consider a binary periodic reference trajectory $b_i(t)=\pm1$ and write the continuous state as $\sigma_i(t)=b_i(t)[1-\epsilon_i(t)]$. The deviation $\epsilon_i(t)$ from saturation satisfies
\begin{equation}
 \epsilon_i(t+1)=1-\tanh\!\left(\beta b_i(t+1)
                         h_i[\bsig(t)]\right).
 \label{eq:epsilon-exact}
\end{equation}
For fixed $\beta$, Eq.~\eqref{eq:epsilon-exact} defines a map $\mathcal F_{\beta,t}$ from $\boldsymbol\epsilon(t)$ to $\boldsymbol\epsilon(t+1)$ along a reference trajectory $\boldsymbol b(t)$. Differentiating Eq.~\eqref{eq:epsilon-exact} and using Eq.~\eqref{eq:field} gives the Jacobian
\begin{equation}
 [D\mathcal F_{\beta,t}]_{ij}=
 \beta[1-\sigma_i(t+1)^2]b_i(t+1)b_j(t)
 \left.\frac{\partial h_i}{\partial\sigma_j}\right|_{\bsig(t)},
 \label{eq:weak-jacobian}
\end{equation}
with $i,j=1,\dots,N$. A positive matrix element means that a deviation at site $j$ increases the deviation at site $i$ in the next generation, an effect suppressed by saturation as $|\sigma_i(t+1)|\to1$.

Over one period $P$, the map and its Jacobian compose as
\begin{equation}
 \mathcal F_\beta=\mathcal F_{\beta,P-1}\circ\cdots\circ\mathcal F_{\beta,0},\qquad
 D\mathcal F_\beta=D\mathcal F_{\beta,P-1}\cdots D\mathcal F_{\beta,0}.
 \label{eq:period-jacobian}
\end{equation}
A localized periodic orbit is a fixed point of $\mathcal F_\beta$ and is linearly stable if all multipliers of $D\mathcal F_\beta$ have modulus less than one. Instability occurs when a multiplier reaches unit modulus; a simple multiplier passing through $+1$ that satisfies the nondegeneracy condition signals a saddle-node bifurcation.

For the stability calculation below, we use the weak-field approximation: since the single-step deviation from a binary configuration is $1-\tanh(\beta|h_i[\boldsymbol b(t)]|)=2/(e^{2\beta|h_i[\boldsymbol b(t)]|}+1)$, we retain deviations only at the weak-field sites $W(t)=\{i:|h_i[\boldsymbol b(t-1)]|=1/2\}$ and keep the remaining sites at their binary values.

\begin{figure}[t]
 \centering
 \includegraphics[width=\columnwidth]{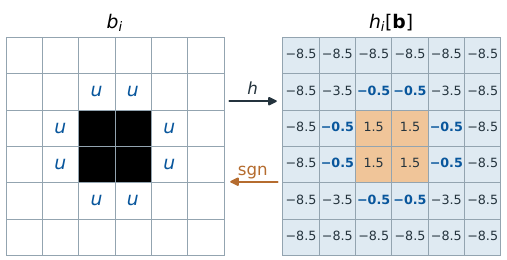}
 \caption{Block in a dead background. Left, black and white cells have $b_i=+1$ and $-1$, respectively. Right, the local field is positive on orange cells and negative on blue cells. Taking its sign recovers the Block. The eight sites with $h_i=-1/2$ share the state $u$ in the symmetric weak-field approximation.}
 \label{fig:block}
\end{figure}

As the simplest example of the stability criterion, consider the Block (Fig.~\ref{fig:block}). Its eight weak-field sites surround the four living cells. In the symmetric subspace they share a continuous state $u$, and keeping the other sites at their binary values gives
\begin{equation}
 u(t+1)=\tanh[\beta(1-\tfrac32u(t)^2)] .
 \label{eq:block-map}
\end{equation}
Solving the fixed-point and unit-derivative conditions yields $u_c\simeq-0.96538$ and $\beta_c\simeq5.07493$; the corresponding full-lattice instability threshold is $5.07490$. Upon heating, the fixed point near $u=-1$ disappears through a saddle-node bifurcation. The escape time from the vicinity of the lost fixed point diverges as $\tau\propto(\beta_c-\beta)^{-1/2}$ (Appendix~\ref{app:bifurcation}).

The same weak-field reduction applies to other localized structures. The thresholds in Table~\ref{tab:thresholds} are obtained from linear stability of the full weak-field period map for nine classical Life structures; the symmetric one-mode reduction used for the Block does not apply to every structure (Appendix~\ref{app:bifurcation}).

\begin{table}[t]
 \caption{First instability thresholds of classical localized structures in the weak-field approximation.}
 \label{tab:thresholds}
 \begin{ruledtabular}
 \begin{tabular}{lccc}
 Structure & Binary pattern & Period & Critical $\beta$\\
 \hline
 Toad & \localstructure{4}{2}{0/1,0/2,0/3,1/0,1/1,1/2} & 2 & 4.587\\
 Beehive & \localstructure{4}{3}{0/1,0/2,1/0,1/3,2/1,2/2} & 1 & 4.927\\
 Beacon & \localstructure{4}{4}{0/0,0/1,1/0,1/1,2/2,2/3,3/2,3/3} & 2 & 4.969\\
 Boat & \localstructure{3}{3}{0/0,0/1,1/0,1/2,2/1} & 1 & 5.015\\
 Loaf & \localstructure{4}{4}{0/1,0/2,1/0,1/3,2/1,2/3,3/2} & 1 & 5.040\\
 Block & \localstructure{2}{2}{0/0,0/1,1/0,1/1} & 1 & 5.075\\
 Ship & \localstructure{3}{3}{0/0,0/1,1/0,1/2,2/1,2/2} & 1 & 5.075\\
 Pond & \localstructure{4}{4}{0/1,0/2,1/0,1/3,2/0,2/3,3/1,3/2} & 1 & 5.103\\
 Blinker & \localstructure{3}{1}{0/0,0/1,0/2} & 2 & 5.433
 \end{tabular}
 \end{ruledtabular}
\end{table}

To relate these local instabilities to macroscopic activation, we examine the subsequent evolution of the destabilized structures in a stable dead background. For example, the Toad expands in all our isolated-structure tests, while the Pond becomes extinct (Appendix~\ref{app:regeneration}).

Figure~\ref{fig:regimes} marks these temperature scales: the blue band spans the thresholds in Table~\ref{tab:thresholds}, and the dotted line indicates $\beta_g$. The nine thresholds lie within $4.59\lesssim\beta\lesssim5.43$, which coincides with the interval over which the macroscopic activity changes in Fig.~\ref{fig:regimes}, and $\beta_g\simeq5.125$ falls inside this range. This agreement supports a picture in which local instabilities supply the activity that spreads and regenerates on larger scales.

\section{Formation of ordered patterns under periodic driving}\label{sec:driven}
\begin{figure*}[t]
 \centering
 \includegraphics[width=0.94\textwidth]{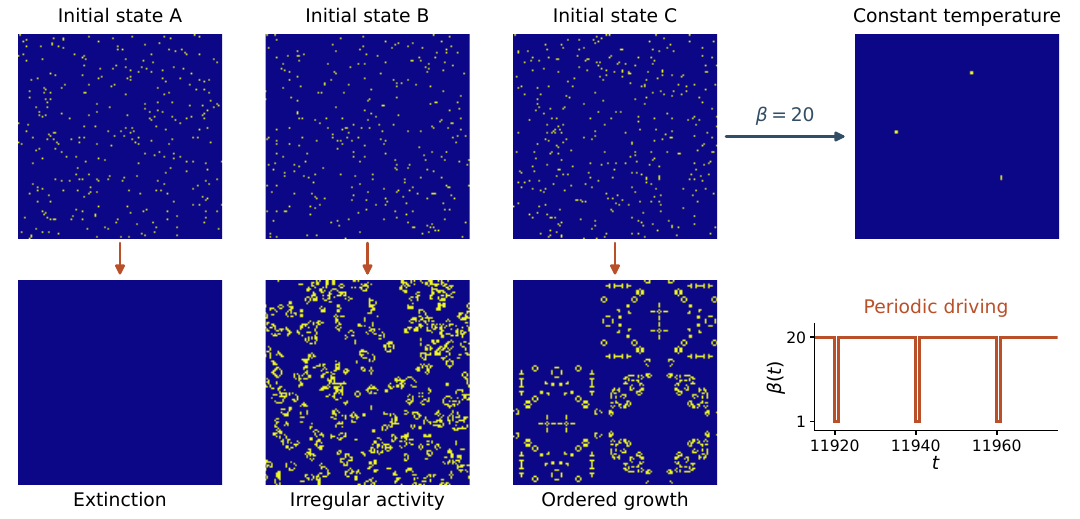}
 \caption{Three independent initial states on a $128\times128$ lattice with $p=0.02$. Downward arrows show the outcomes of the same periodic drive at $t=11990$. The rightward arrow shows the outcome for state C at the same time with $\beta=20$ held constant. The lower right panel shows three periods of the drive.}
 \label{fig:pulses}
\end{figure*}

Varying the local-field response in time offers a simple way to control the dynamics. We have explored one such driving protocol and found that a periodic thermal pulse produces qualitatively different outcomes, including large-scale ordered growth from sparse random configurations. We set
\begin{equation}
 \beta(t)=
 \begin{cases}
 1, & t=0\pmod P,\\
 20, & \text{otherwise},
 \end{cases}
 \qquad P=20.
 \label{eq:pulse}
\end{equation}
Here $\beta(t)$ is used in the update from $t$ to $t+1$. Thus one update per period uses $\beta=1$, while the other nineteen use $\beta=20$. We consider independent binary initial states with live-cell probability $p$ on an $L\times L$ periodic lattice. Figure~\ref{fig:pulses} shows three possible outcomes from the same initial-state distribution: extinction, ordered growth, and irregular activity. In the first, all live cells eventually disappear. In the second, a localized region expands into a large-scale symmetric pattern. In the third, live cells persist at late times without such spatial order.

\begin{figure*}[t]
 \centering
 \includegraphics[width=0.94\textwidth]{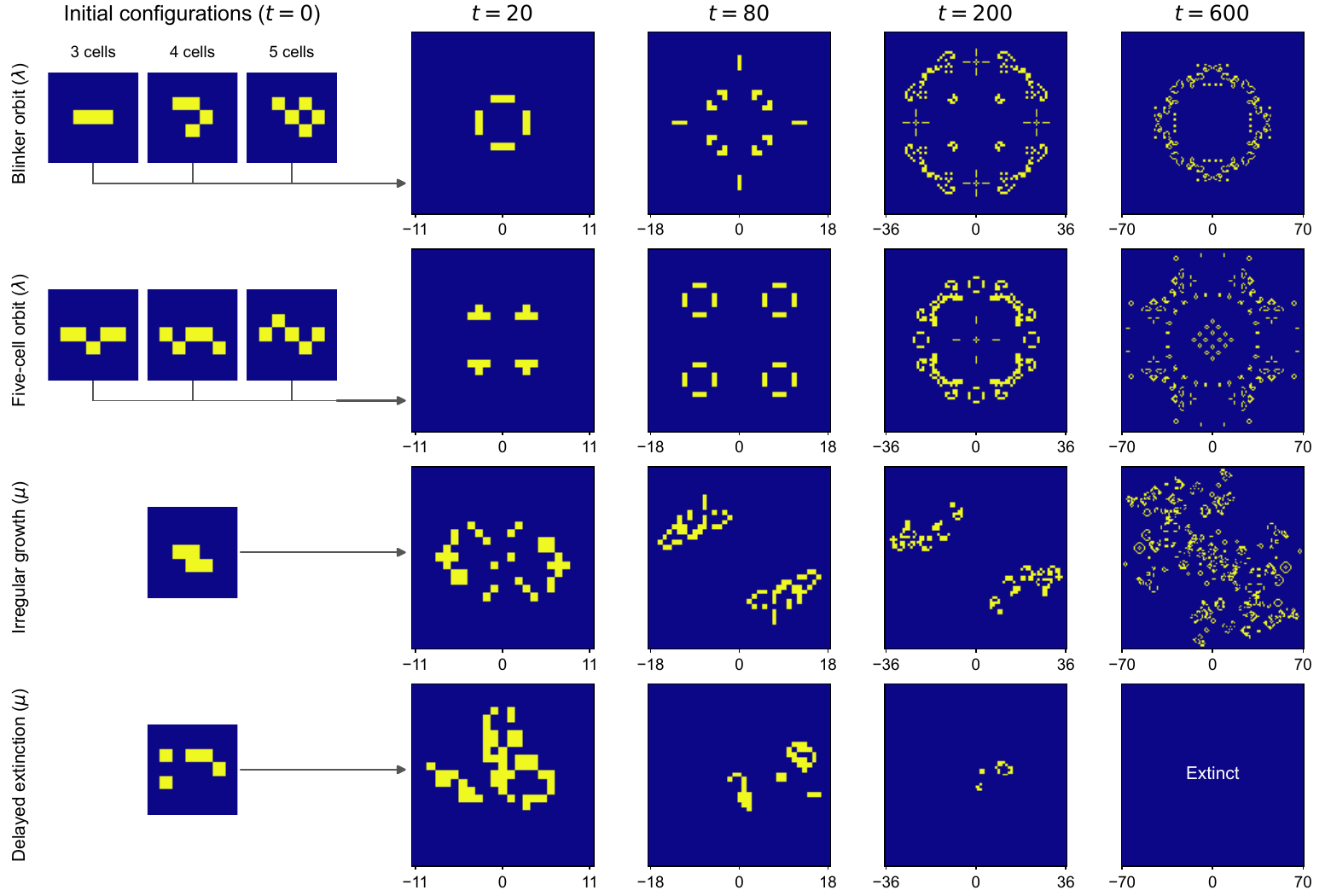}
 \caption{Local trajectories under periodic driving. The upper two rows show the Blinker-type and five-site-type ordered-growth trajectories. Converging arrows indicate equivalent positive-state patterns up to lattice symmetries after the first cycle. The lower rows illustrate irregular growth and delayed extinction. Snapshots in each time column use the same spatial scale.}
 \label{fig:growth}
\end{figure*}

The pulse changes the continuous states of localized structures, altering the local fields responsible for subsequent birth and death events. To relate these outcomes to the initial configuration, we examine how isolated clusters evolve in a dead background (Fig.~\ref{fig:growth}). Different initial clusters can enter the same ordered-growth trajectory. We identify two types of ordered growth, one originating from the Blinker and a second from distinct five-site configurations. We call all initial clusters that enter either trajectory ordered-growth seeds. Other clusters may interfere with their growth, including those that eventually die after a transient.

To count these two types, we enumerate connected initial clusters containing up to five live cells, treating two live cells as connected when they lie within two rows and two columns of each other. Clusters entering either ordered-growth trajectory are counted as seeds. The remaining clusters surviving to generation 80 are classified as interfering clusters (Appendix~\ref{app:seeds}).

With the two classes identified, the expected numbers of ordered-growth seeds and interfering clusters in the random initial configuration are
\begin{align}
 \lambda&=L^2\sum_{\alpha\in\text{ordered seeds}}
     g_\alpha p^{k_\alpha}(1-p)^{m_\alpha},\label{eq:lambda}\\
 \mu&=L^2\sum_{\alpha\in\text{interfering clusters}}
     g_\alpha p^{k_\alpha}(1-p)^{m_\alpha}.
 \label{eq:mu}
\end{align}
Here $k_\alpha$ and $m_\alpha$ are the numbers of live cells in cluster $\alpha$ and empty cells in its isolation shell, and $g_\alpha$ is the number of distinct lattice orientations.

In the dilute limit we approximate cluster counts by independent Poisson variables. Assuming that global order requires exactly one seed and no interfering cluster, and that the absence of both types leads to extinction, the ordering and extinction probabilities are
\begin{align}
 P_{\rm ord}&\simeq\lambda e^{-(\lambda+\mu)},\label{eq:order}\\
 P_{\rm dead}&\simeq e^{-(\lambda+\mu)}.\label{eq:dead}
\end{align}
The irregular-activity probability is the remaining probability. Increasing $p$ favors the formation of ordered-growth seeds, but also increases competition between seeds and the occurrence of interfering clusters. The competition produces a maximum in the ordering probability.

\begin{figure}[t]
 \centering
 \includegraphics[width=\columnwidth]{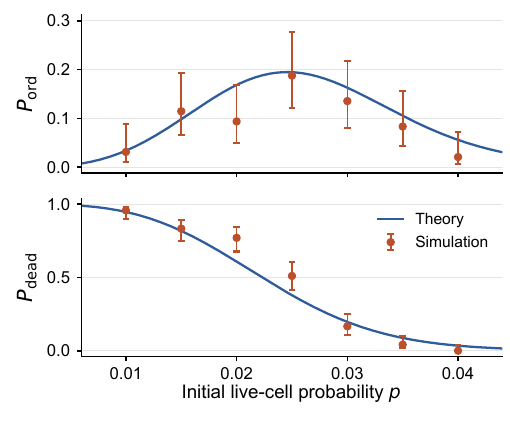}
 \caption{Ordering and extinction probabilities versus initial live-cell probability for $L=128$. Solid curves are the predictions of Eqs.~\eqref{eq:order} and \eqref{eq:dead}. Symbols are results from 96 independent realizations per density, with Wilson 95\% intervals.}
 \label{fig:probability}
\end{figure}

Figure~\ref{fig:probability} compares these predictions with direct simulations. The cluster model captures the nonmonotonic dependence of the ordering probability on $p$ for $L=128$. The approximation accounts for statistical competition between the two types of clusters; their detailed interactions during growth remain to be understood.

\section{Discussion}\label{sec:discussion}
The results above rest on a simple difference from binary Life. In the binary update only the sign of the local field enters; replacing the sign function with a hyperbolic tangent makes the response depend on the field magnitude as well. This allows us to follow the orbits of familiar Life structures away from the binary limit and to identify the sites most susceptible to perturbations.

The instability thresholds of localized structures lie within the range over which macroscopic activity changes, suggesting that loss of local stability plays an important role in the onset of collective activity. Whether such activity is sustained, however, also depends on how destabilized structures evolve and interact. A quantitative description of the transition therefore requires relating local stability to the growth and regeneration of active clusters.

Beyond the fixed-parameter dynamics, periodic driving offers a way to control the growth of localized structures, raising the question of whether a given protocol can selectively favor one structure over another. To answer this, one needs to understand how the spatial distribution of local fields and the intrinsic dynamics of each structure shape its response to periodic perturbations.

These field magnitudes are not uniquely fixed by the binary rule. A common positive rescaling of the fields can be absorbed into $\beta$, but changing their relative magnitudes can alter the order in which localized structures lose stability. Comparing local fields that reproduce the same binary rule would help clarify which instabilities and growth patterns persist across continuous extensions of Life.

\appendix
\section{Bifurcation analysis of the two instability mechanisms}\label{app:bifurcation}
\subsection{Period-doubling of the uniform trajectory}
At the first fixed-point instability of Sec.~\ref{sec:uniform}, let $z=m-m_*$.
The Taylor expansion of the map in Eq.~\eqref{eq:uniform-map} at the critical point gives
\begin{equation}
 z(t+1)=-z(t)+c_2z(t)^2+c_3z(t)^3+O(z^4),
 \label{eq:flip-expansion}
\end{equation}
where $c_2=f_\beta''(m_*)/2$ and $c_3=f_\beta'''(m_*)/6$.
Applying the expansion twice yields
\begin{equation}
 z(t+2)=z(t)-2(c_3+c_2^2)z(t)^3+O(z^4).
 \label{eq:flip-normal}
\end{equation}
The cubic coefficient at $\beta_c^{(1)}$ is approximately $-8.61618$.
The one-step multiplier decreases through $-1$ as $\beta$ increases through $\beta_c^{(1)}$, so the two-step multiplier increases through $+1$.
The negative cubic term saturates the growth, giving a supercritical flip bifurcation.
Balancing the leading linear growth proportional to $(\beta-\beta_c^{(1)})z$ with the cubic term gives $|z|\propto\sqrt{\beta-\beta_c^{(1)}}$, hence Eq.~\eqref{eq:activity-scaling}.

\subsection{Saddle-node escape of localized trajectories}
Consider a periodic weak-field map $\mathcal F_\beta$ from Sec.~\ref{sec:local} with a fixed point $\boldsymbol\epsilon_c$ at $\beta_c$.
For a simple critical multiplier $+1$, let $\boldsymbol v$ and $\boldsymbol w$ be the right and left eigenvectors of $D\mathcal F_{\beta_c}$, normalized by $\boldsymbol w^\mathsf T\boldsymbol v=1$.
If the other multipliers lie inside the unit circle, the local motion along the critical mode can be expressed using $z=\boldsymbol w^\mathsf T(\boldsymbol\epsilon-\boldsymbol\epsilon_c)$.
Taylor expansion and projection onto $\boldsymbol w$ give
\begin{align}
 z(t+P)-z(t)&=a(\beta_c-\beta)+bz(t)^2
             +O(z^3,z\delta,\delta^2),\label{eq:fold-normal}\\
 a&=-\boldsymbol w^\mathsf T\partial_\beta\mathcal F_\beta,\notag\\
 b&=\tfrac12\boldsymbol w^\mathsf T
 D^2\mathcal F_\beta[\boldsymbol v,\boldsymbol v],\notag
\end{align}
where $\delta=\beta_c-\beta$ and the derivatives are evaluated at the critical fixed point.
For nonzero $a,b$ with $ab>0$, the low-temperature side contains the nearby fixed points. On the other side the trajectory passes slowly through the region of the former fixed points.
Choosing the mode direction such that $a,b>0$ and replacing the small increments by a continuous change over each cycle gives the leading escape time
\begin{equation}
 \tau\simeq P\int_{-\infty}^\infty\frac{dz}{a\delta+bz^2}
 =\frac{P\pi}{\sqrt{ab(\beta_c-\beta)}}.
 \label{eq:fold-time}
\end{equation}
The escape law assumes a single critical multiplier $+1$ with $ab>0$ and all other multipliers inside the unit circle. The symmetric one-mode reduction used for the Block does not apply to every structure: for Toad the first unstable mode is odd under inversion about its center and is absent from the symmetric subspace, while Beehive has two symmetry-related multipliers reaching $+1$ simultaneously. The thresholds in Table~\ref{tab:thresholds} follow from linear stability of the full weak-field period map alone.

For the symmetric Block map in Eq.~\eqref{eq:block-map}, $z=u-u_c$ and $P=1$. With $a\simeq0.0270752$ and $b\simeq13.6710$, Eq.~\eqref{eq:fold-time} gives $\tau\simeq5.164/\sqrt{\beta_c-\beta}$.

\section{Isolated growth and cluster regeneration}\label{app:regeneration}
We initialized each structure in Table~\ref{tab:thresholds} in a dead background at six offsets $\beta_c-\beta=0.02,0.15,0.4,0.6,0.8,1.0$ from its weak-field threshold. For each offset we evolved two initial conditions: the binary configuration and a configuration with random weak-field deviations of at most $10^{-6}$. The simulations used a saturated dead background in double precision, retained two layers of dead sites, and stopped upon extinction, reaching an extent of 320 sites, or after 1000 updates. Toad expanded and Pond became extinct in all twelve trials of each.

To compute the mean offspring matrix, we describe a parent cluster by its continuous configuration $X$ in a square block of side $\ell$. After evolving it independently in a dead background for $\Delta t$ updates, we divide the resulting configuration into child blocks of the original size. The mean activity in child block $r$ over the last $w$ updates is
\begin{equation}
 a_r(X)=\frac{1}{2w\ell^2}\sum_{t=\Delta t-w}^{\Delta t-1}
 \sum_{i\in r}|\sigma_i(t+1;X)-\sigma_i(t;X)|.
 \label{eq:cluster-activity}
\end{equation}
We use $\ell=24$, $\Delta t=48$, and $w=16$ and group active blocks into two classes, $0.04<a_r<0.12$ and $a_r\geq0.12$.
The matrix element $R_{\eta\alpha}(\beta)$ is the mean number of active children of class $\eta$ produced by one parent of class $\alpha$. For independent parents with fixed within-class distributions, the growth criterion in Sec.~\ref{sec:local} uses the spectral radius of this matrix restricted to classes accessible from the initial population.

Each of two initial parent libraries contains 32 blocks sampled from a $128\times128$ random lattice evolved at $\beta=4.5$ for 400 updates from $p=0.35$.
At each subsequent regeneration step we sample 32 blocks with replacement from all active offspring of the current parents, carrying their activity classifications forward.
We pool the counts of parents and their offspring of each type over regeneration steps three through six and over the two libraries, yielding spectral radii of approximately $1.031$ and $0.905$ at $\beta=5.1$ and $5.2$, respectively.
Linear interpolation to radius one gives $\beta_g\simeq5.125$.
This estimate depends on the block size, activity threshold, parent distribution, and evolution interval. The approximation neglects correlations between neighboring offspring and interactions across block boundaries. At $\beta=5.2$, an active strip of initial width 63 expanded on a $128\times512$ periodic lattice even though the independent-cluster model predicted decay.

\section{Cluster enumeration and order criteria}\label{app:seeds}
\subsection{Enumeration and verification of growth seeds}
Under the pulse protocol of Sec.~\ref{sec:driven}, only the Blinker produced ordered growth among isolated clusters of up to three live cells connected within five rows and five columns (610 distinct triples). For Table~\ref{tab:seeds}, we reduced the connection range to two rows and two columns and enumerated clusters of up to five live cells.

\begin{table}[t]
 \caption{Initial clusters connected when live cells lie within two rows and two columns of each other, counted up to translations, rotations, and reflections. Interfering clusters survive to generation 80 without being confirmed as either ordered-growth type.}
 \label{tab:seeds}
 \begin{ruledtabular}
 \begin{tabular}{rrrrr}
 Sites & Classes & Blinker & Five-site & Interfering\\
 \hline
 1 & 1 & 0 & 0 & 0\\
 2 & 5 & 0 & 0 & 0\\
 3 & 31 & 1 & 0 & 0\\
 4 & 430 & 15 & 0 & 20\\
 5 & 6634 & 271 & 3 & 552
 \end{tabular}
 \end{ruledtabular}
\end{table}

All 176 clusters that reached the Blinker template within four cycles met the order criterion below when evolved in isolation on a $128\times128$ lattice through generation 721. Of the 686 other survivors at four cycles, 114 later produced ordered growth, including the three five-site seeds. Both early and delayed seeds contribute to $\lambda$. The remaining 572 clusters survived to generation 80 and contribute to $\mu$ even if they later died out.

\subsection{Order criterion and fit quality}
We measure rotational order using the indicator $\chi_i(t)=\mathbf 1_{\{\sigma_i(t)>0\}}$.
For a nonempty pattern the maximum overlap with its $90^\circ$ rotation is
\begin{equation}
 Q(t)=\max_{\vec a}
 \frac{\sum_i\chi_i(t)\chi_{R^{-1}(i-\vec a)}(t)}
      {\sum_i\chi_i(t)} ,
 \label{eq:rotation}
\end{equation}
where $R$ is the lattice rotation and $\vec a$ runs over all translations on the periodic lattice.
We classify a configuration as ordered if at least three of the four same-phase snapshots at generations $661,681,701,721$ have $Q\geq0.75$ and at least 132 positive sites.
Extinction means that all four snapshots contain no positive site. Other outcomes are classified as irregular activity.

For $L=128$, Eq.~\eqref{eq:order} peaks at $P_{\rm ord}\simeq0.195$ near $p=0.0246$. Across the seven sampled densities, the root-mean-square error in the ordering probability is $0.0345$ for the full model and $0.187$ when all ordered-growth seeds are retained but interference is neglected ($\mu=0$).

\bibliographystyle{apsrev4-2}
\bibliography{continuous_life_dynamics}
\end{document}